\documentclass[conference]{IEEEtran}
\IEEEoverridecommandlockouts

\usepackage{sty/style}
\usepackage{sty/tikzdrawings}
\usepackage{standalone}

\def\BibTeX{{\rm B\kern-.05em{\sc i\kern-.025em b}\kern-.08em
    T\kern-.1667em\lower.7ex\hbox{E}\kern-.125emX}}
\begin{document}

%%%%%%%%%%%%%%%%%%%%%%%%%%%%%%%%%%%%%%%%%%%%%%%%%%%%%%%%%%%
%% Titel, Authors, and Thanks
%%%%%%%%%%%%%%%%%%%%%%%%%%%%%%%%%%%%%%%%%%%%%%%%%%%%%%%%%%%
\title{A Method for Optimizing Arrangements of Minimum-Scattering Antennas\\
\thanks{
The authors thank Christoph Studer, whose contributions merited authorship but whose submission quota for the 2026 Asilomar Conference on Signals, Systems, and Computers had already been reached. 

This work was funded in part by armasuisse and by the Swiss State Secretariat for Education, Research, and Innovation (SERI) under the SwissChips initiative.

The authors used Anthropic Claude Opus 5.5 during preparation of this manuscript for language and grammar editing, and as an auxiliary tool for coding. Claude was not used to generate scientific results or conclusions. All AI-assisted suggestions and outputs were independently evaluated and, where applicable, verified by the authors, who take full responsibility for the content of the manuscript.}
}
\author{\IEEEauthorblockN{Georg Schwan$^\text{1}$, Nic Cantieni$^\text{1}$, Jaden Holborn$^\text{1}$, Raphael T. L. Rolny$^\text{2}$, and Alexander Stutz-Tirri$^\text{1}$
\\[0.3cm]
\em $^\text{1}$ETH Zurich, Switzerland; 
$^\text{2}$armasuisse Science and Technology, Switzerland
\\
email: gschwan@ethz.ch, ncantieni@ethz.ch, jholborn@ethz.ch, raphael.rolny@armasuisse.ch, alstutz@ethz.ch
}
}

\maketitle
%%%%%%%%%%%%%%%%%%%%%%%%%%%%%%%%%%%%%%%%%%%%%%%%%%%%%%%%%%%
%% Abstract
%%%%%%%%%%%%%%%%%%%%%%%%%%%%%%%%%%%%%%%%%%%%%%%%%%%%%%%%%%%

%%%%%%%%%%%%%%%%%%%%%%%%%%%%%%%%%%%%%%%%%%%%%%%%%%%%%%%%%%%
%% Abstract
%%%%%%%%%%%%%%%%%%%%%%%%%%%%%%%%%%%%%%%%%%%%%%%%%%%%%%%%%%%
\begin{abstract}
Equipping wireless communication and sensing systems with multiple antennas enables them to focus signal power in specific directions.
The resulting improvement of the signal power in a given direction is quantified by the array gain.
The array gain strongly depends on the mutual coupling between the antennas, which is commonly regarded as detrimental.
In most systems, the antennas are therefore spaced half a wavelength apart to keep mutual coupling low.
However, mutual coupling does not always degrade the array gain, but can also increase it.
In this paper, we propose a method for arranging physically realizable antennas that can be approximated as minimum-scattering antennas to optimize the array gain over a wide range of directions.
Using this method, we design and fabricate arrangements of monopole antennas that achieve a higher array gain than ideal uncoupled antennas could achieve.
We validate our results with full-wave electromagnetic simulations and real-world measurements.
Our results demonstrate that mutual coupling can be exploited to increase the array gain.
\end{abstract}

%%%%%%%%%%%%%%%%%%%%%%%%%%%%%%%%%%%%%%%%%%%%%%%%%%%%%%%%%%%
%% Body
%%%%%%%%%%%%%%%%%%%%%%%%%%%%%%%%%%%%%%%%%%%%%%%%%%%%%%%%%%%
%%%%%%%%%%%%%%%%%%%%%%%%%%%%%%%%%%%%%%%%%%%%%%%%%%%%%%%%%%%
%% Introduction
%%%%%%%%%%%%%%%%%%%%%%%%%%%%%%%%%%%%%%%%%%%%%%%%%%%%%%%%%%%
\section{Introduction}\label{sec:introduction}

Equipping wireless communication or sensing systems with multiple antennas enables them to perform beamforming, i.e., to focus the transmitted or received signal power in specific directions~\cite{van_veen_buckley_beamforming_a_versatile_approach_to_spatial_filtering}.
The resulting improvement of the signal power in a given direction is quantified by the \emph{array gain}.
As shown, for example, by Ivrla\v{c} and Nossek in~\cite{ivrlac_nossek_toward_a_circuit_theory_of_communication}, the array gain strongly depends on the mutual coupling between the antennas of a multi-antenna system.
The mutual coupling, in turn, depends on the spatial arrangement of the antennas.
One would therefore expect that certain antenna arrangements are more advantageous than others in terms of array gain.
At this point, a skeptical reader might ask whether mutual coupling does not always degrade the array gain. 
After all, most deployed multi-antenna wireless systems space their antennas half a wavelength apart to keep mutual coupling low.
Nonetheless, there is indeed evidence that mutual coupling can improve the array gain---at least in certain directions.
As an example, consider the uniform linear array of isotropic radiators analyzed in~\cite{ivrlac_nossek_toward_a_circuit_theory_of_communication}.
For such idealized antennas, Ivrla\v{c} and Nossek demonstrated that positioning them close together leads to a higher array gain along the axis of the array than uncoupled antennas can achieve.
This example, however, has a critical limitation: The array gain is large only along the axis of the array.
Many applications require a high array gain across the full azimuth plane, i.e., beams that can be steered over $\SI{360}{\degree}$.
Therefore, it is natural to ask whether there are arrangements that lead to a high array gain over a wide range of directions---and, if such arrangements exist, how we can find them for physically realizable antennas, i.e., antennas that one can actually build.

\blankfootnote{
{\em Notation:} We write general vectors and matrices in lowercase (e.g.,~$\vect{a}$) and uppercase (e.g.,~$\mat{A}$) boldface, respectively.
We set phasors (cf.~\cite[Def.~1]{stutz_schwan_studer_efficient_and_physically_consistent_modeling_of_reconfigurable_electromagnetic_structures}) in red sans-serif (e.g.,~$\phs{a}$) and phasor vectors in red sans-serif boldface (e.g.,~$\phv{a}$).
The superscripts~$^\T$ and~$^\He$ denote the transpose and conjugate transpose, respectively.
We denote the $N\times N$ identity matrix by~$\mat{I}_N$, the diagonal matrix with the elements of the vector~$\vect{a}$ on its main diagonal by~$\diag(\vect{a})$, the Euclidean norm by~$\|\cdot\|_2$, and operators by blackboard bold font (e.g.,~$\mathbb{S}$).
We select the $n$th element of the vector~$\vect{a}$ via~$[\vect{a}]_n$ and the element in the $m$th row and $n$th column of the matrix~$\mat{A}$ via~$[\mat{A}]_{m,n}$.
The real part of a complex number~$z\in\mathbb{C}$ is~$\Re\{z\}$, and $j$ denotes the imaginary unit.
At frequency~$f$, the free-space wavenumber is~$k\triangleq 2\pi f\sqrt{\mu_\up{0}\varepsilon_\up{0}}$, the free-space impedance is $Z_\up{0}\triangleq\sqrt{\mu_\up{0}/\varepsilon_\up{0}}$, and the free-space wavelength is $\lambda\triangleq (\sqrt{\varepsilon_\up{0} \mu_\up{0}}f)^{-1}$, where $\mu_\up{0}$ and~$\varepsilon_\up{0}$ are the permeability and permittivity of free space.
We use the physicist's spherical coordinates~\cite{ISO_quantities_and_units_2_mathematics}~$(r,\,\theta,\,\varphi)$ with radial distance~$r$, polar angle~$\theta$, and azimuthal angle~$\varphi$, and denote the corresponding local unit vectors by~$\hat{\vect{r}}$,~$\hat{\vect{\theta}}$, and~$\hat{\vect{\varphi}}$.
Finally, the set of all angles is $\Omega\triangleq[0,\pi]\times[0,2\pi)$, and $L^2$ denotes the Lebesgue space of square-integrable functions on~$\Omega$.
}

\subsection{Contributions}

In this paper, we propose a method for arranging physically realizable antennas such that they achieve a high array gain over a wide range of directions.
The method applies to antennas that can be approximated as minimum-scattering antennas~\cite{kahn_kurss_minimum_scattering_antennas}.
Using our method, we then (i) design, (ii) fabricate, and (iii)~measure multiple monopole antenna arrays that lead to a high array gain over a wide range of directions.
Finally, we analyze the wideband behavior of these monopole antenna arrays and investigate the effect of non-ideal matching on their array gain.

%

%

%%%%%%%%%%%%%%%%%%%%%%%%%%%%%%%%%%%%%%%%%%%%%%%%%%%%%%%%%%%
%% Framework
%%%%%%%%%%%%%%%%%%%%%%%%%%%%%%%%%%%%%%%%%%%%%%%%%%%%%%%%%%%

\section{Framework}\label{sec:framework}

\begin{figure}[t]
    \centering
    \begin{tikzpicture}

% ---------------------------------------------------------------------------%
% -- Parameters (all lengths in mm) ---------------------------------------- %
% ---------------------------------------------------------------------------%

% simplified version of [BAMUDA, Fig. 1]: no port voltages or currents

\def\smTop{52}          % top of the titles and the boundaries
\def\smBot{5}           % lower end of the boundaries
\def\smYa{39}           % upper wire of port 1
\def\smDown{20}         % port 1 -> port N
\def\smH{8}             % distance between the two wires of a port
\def\smXpa{9.5}         % left side of the PA borders
\def\smXsrc{22}         % PA source
\def\smXz{27}           % PA impedance
\def\smXa{39}           % RF frontend | matching network
\def\smXb{63}           % matching network | radiating structure
\def\smXc{82}           % radiating structure | far field
\def\smXst{49}          % center of the S_M box
\def\smXsr{73}          % center of the S_R box
\def\smW{12}            % width of the S_M and S_R boxes
\def\smYwave{2}         % power waves (center between the two arrows)
\pgfmathsetmacro{\smYmid}{\smYa-\smH/2-\smDown/2}   % vertical center of the ports

\tikzset{
    smBound/.style={td/narrow, line cap=butt, dash pattern=on 6pt off 3pt},
    smArrow/.style={td/fine, arrows={-Stealth[inset=0, length=5pt, angle'=35]}},
}

% ---------------------------------------------------------------------------%
% -- Actual figure --------------------------------------------------------- %
% ---------------------------------------------------------------------------%

\tikzset{myfig/.pic={
  \begin{scope}[x=1mm, y=1mm, font=\small]

    % -- titles and boundaries --------------------------------------------- %

    \foreach \x in {\smXa, \smXb, \smXc}{
        \draw[smBound] (\x,\smTop) -- (\x,\smBot);
    }

    \node[anchor=north, align=center] at (\smXa/2+5,\smTop) {\normalsize RF frontend};
    \node[anchor=north, align=center] at (\smXa/2+\smXb/2,\smTop) {\normalsize matching\\ \normalsize network};
    \node[anchor=north, align=center] at (\smXb/2+\smXc/2,\smTop) {\normalsize radiating\\ \normalsize structure};
    \node[anchor=north] at (\smXc+7,\smTop) {\normalsize far field};

    % -- PAs and wires ----------------------------------------------------- %

    \foreach \n [count=\i from 0] in {1, N}{
        \begin{scope}[shift={(0,-\i*\smDown)}]
            % wires, running underneath the S_M and S_R boxes
            \draw[td/narrow] (\smXsrc,\smYa) -- (\smXb/2+\smXc/2,\smYa);
            \draw[td/narrow] (\smXsrc,\smYa-\smH) -- (\smXb/2+\smXc/2,\smYa-\smH);
            \draw[td/narrow] (\smXsrc,\smYa-\smH) -- (\smXsrc,\smYa);

            % PA border
            \draw[td/narrow, line cap=butt, dashed, color=grey] (\smXpa,\smYa-10) rectangle (31,\smYa+5.2);
            \node[anchor=north west, color=grey] at (\smXpa-1,\smYa-10) {PA $\n$};

            % PA source
            \draw[td/narrow, fill=white] (\smXsrc,\smYa-\smH/2) circle (2.8);
            \draw[td/narrow] (\smXsrc,\smYa-\smH/2-2.8) -- (\smXsrc,\smYa-\smH/2+2.8);
            \node[anchor=east, inner sep=1pt] at (\smXsrc-3,\smYa-\smH/2) {\footnotesize $\phs{v}_{\up{Tx},\n}$};

            % PA impedance
            \draw[td/narrow, fill=white] (\smXz-3,\smYa-1.2) rectangle (\smXz+3,\smYa+1.2);
            \node[anchor=south, inner sep=0.5pt] at (\smXz,\smYa+1.4) {\footnotesize $Z_{\up{Tx},\n}$};
        \end{scope}
    }

    % -- ports ------------------------------------------------------------- %

    \foreach \x/\n in {\smXa/N, \smXb/N}{
        \foreach \y in {\smYa, \smYa-\smH, \smYa-\smDown, \smYa-\smH-\smDown}{
            \draw[td/narrow, fill=white] (\x,\y) circle (.9);
        }

        % dots
        \foreach \d in {-1.4,0,1.4}{
            \fill[color=grey] (\x-3,\smYmid+0.4+\d) circle (.2);
        }
        \node[anchor=west, color=grey, fill=white, inner sep=1pt] at (\x-2,\smYmid+0.4) {\footnotesize ($\n$)};
    }

    % -- matching network and radiating structure -------------------------- %

    \draw[td/narrow, fill=white] (\smXst-\smW/2,\smYa-\smH-\smDown-3) rectangle (\smXst+\smW/2,\smYa+3);
    \node at (\smXst,\smYmid) {\large $\mat{S}_\up{M}$};

    \draw[td/narrow, fill=white] (\smXsr-\smW/2,\smYa-\smH-\smDown-3) rectangle (\smXsr+\smW/2,\smYa+3);
    \node at (\smXsr,\smYmid) {\large $\oper{S}_\up{R}$};

    % -- far field --------------------------------------------------------- %

    % far-field wave, starting 1 mm right of the boundary; the straight end is
    % 1 mm shorter, so the arrow tip stays within the column width
    \draw[shift={(\smXc+1,\smYmid)}, td/narrow] plot[smooth, tension=.8] coordinates {(0,0) (1.5,0) (3,.5) (4.5,-1) (6,1.75) (7.5,-1.75) (9,1) (10.5,-.25) (12,0) (12.5,0)};
    \draw[shift={(\smXc+1,\smYmid)}, arrows={-Stealth[inset=0, length=5pt, angle'=35]}] (12.5,0) -- (13.5,0);

    % -- power waves ------------------------------------------------------- %

    \foreach \x/\s in {\smXa/M, \smXb/R}{
        \draw[smArrow] (\x-5,\smYwave+2) -- (\x+5,\smYwave+2);
        \node[anchor=north] at (\x,\smYwave+1.8) {\footnotesize $\phv{a}_\up{\s}$};
        \draw[smArrow] (\x+5,\smYwave-2) -- (\x-5,\smYwave-2);
        \node[anchor=north] at (\x,\smYwave-2.2) {\footnotesize $\phv{b}_\up{\s}$};
    }
    \draw[smArrow] (\smXc-5,\smYwave+2) -- (\smXc+5,\smYwave+2);
    \node[anchor=north] at (\smXc,\smYwave+1.8) {\footnotesize $\phv{a}_\up{F}$};

  \end{scope}
}}

% ---------------------------------------------------------------------------%
% -- Print out ------------------------------------------------------------- %
% ---------------------------------------------------------------------------%

\tdPrintFig[padding=0.5mm, width=\columnwidth]{myfig}

\end{tikzpicture}
\caption{Structure of the model used in this paper. From left to right: The \emph{RF frontend} consists of~$N$ power amplifiers; the \emph{matching network} connects the power amplifiers to the antennas; and the \emph{radiating structure} consists of~$N$ antennas that radiate into the \emph{far-field region}.}
\label{fig:system_model}
\end{figure}
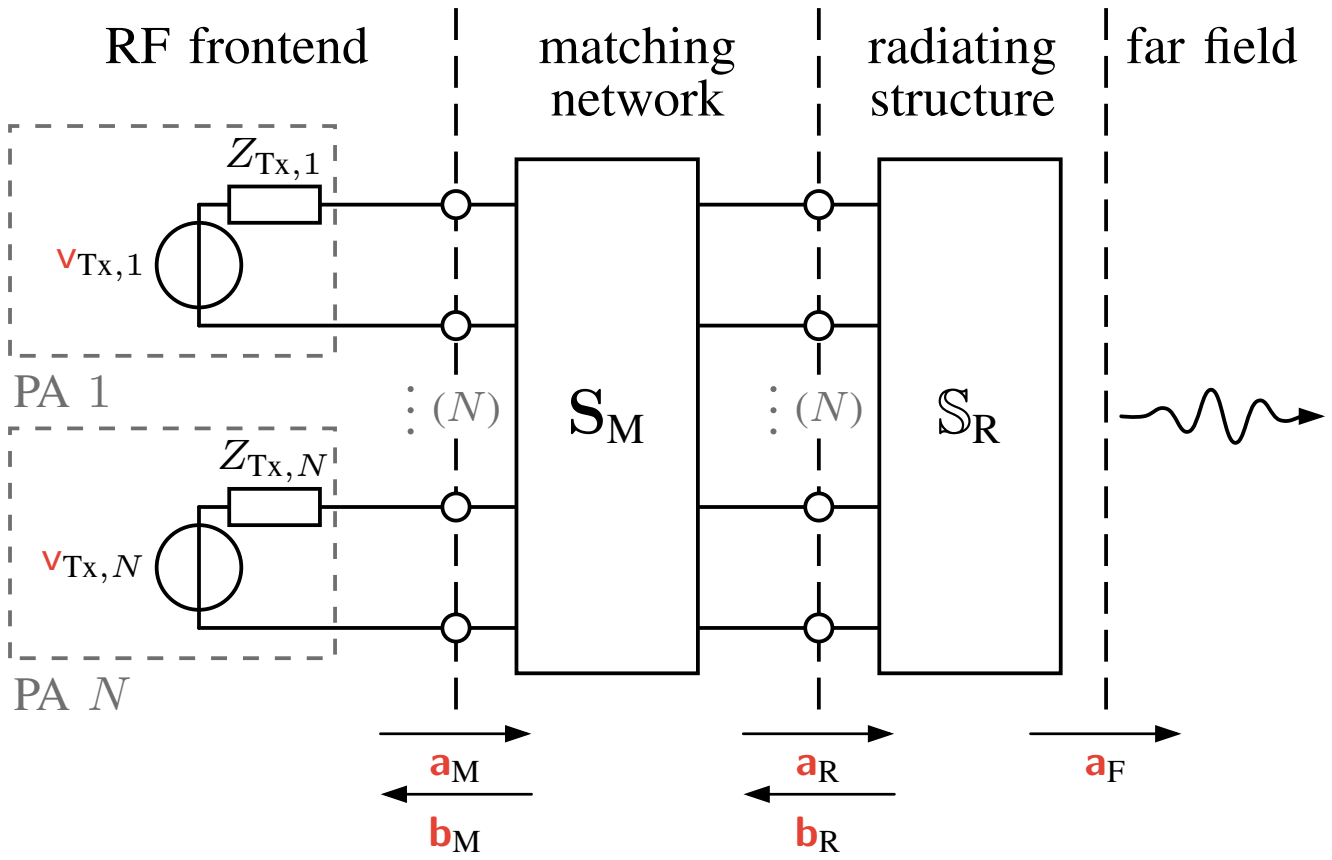

The modeling framework used in this paper is based on~\cite[Sec.~II]{stutz_schwan_studer_efficient_and_physically_consistent_modeling_of_reconfigurable_electromagnetic_structures}.
As illustrated in~\fref{fig:system_model}, the model can be divided into four components: (i)~the far-field region, (ii)~the radiating structure, (iii)~the matching network, and (iv)~the RF frontend.
We now detail each of these four components in this order.

\subsection{The Four Model Components}\label{sec:system_model}

First, we consider the electromagnetic (EM) waves that an antenna radiates into its \emph{far-field region}.
Let~$\phv{E}(r,\theta,\varphi)\in\mathbb{C}^3$ denote the phasor vector of the electric field at the coordinates~$(r,\theta,\varphi)$.
Far away from a transmitting antenna, the electric field can be approximated using~\cite[Eq.~5.12]{nieto_vesperinas_scattering_and_diffraction_in_physical_optics}
\begin{align}
    \lim_{r\rightarrow\infty}
    r\,\phv{E}(r,\theta,\varphi)
    =
    \phv{E}^\nearrow(\theta,\varphi)e^{-jkr},
    \label{eq:far_field_limit}
\end{align}
where $\phv{E}^\nearrow(\theta,\varphi)\in\mathbb{C}^3$ is the outgoing far-field pattern of the electric field. 
In the far-field region, this pattern (i) is practically transverse with respect to the radial direction~$\hat{\vect{r}}$ and (ii) also fully determines the magnetic field. 
Consequently, the following \emph{outgoing far-field power-wave pattern} fully describes the EM waves radiated into the far-field region:
\begin{align}
    \phv{a}_\up{F}:\Omega\rightarrow\mathbb{C}^2,
    \,
    (\theta,\varphi)\mapsto
    \frac{1}{\sqrt{Z_\up{0}}}
    \begin{bmatrix}
        \hat{\vect{\theta}}^\T\phv{E}^\nearrow(\theta,\varphi)
        \\
        \hat{\vect{\varphi}}^\T\phv{E}^\nearrow(\theta,\varphi)
    \end{bmatrix}\!.
    \label{eq:far_field_power_wave}
\end{align}

Second, the \emph{radiating structure} consists of~$N\in\mathbb{N}$ antennas and forms the interface between the guided (wired) signals inside a wireless system and the unguided (wireless) EM waves that the system radiates.
To formalize the unguided waves, we rely on the far-field power-wave pattern~$\phv{a}_\up{F}$ introduced above.
Analogously, to formalize the guided waves, we rely on \emph{circuit-theoretic power waves} (cf.~\cite[Eq.~1]{kurokawa_power_waves_and_scattering}).
Let~\mbox{$\phv{a}_\up{R}\in\mathbb{C}^N$} and~\mbox{$\phv{b}_\up{R}\in\mathbb{C}^N$} denote the incoming and outgoing circuit-theoretic power waves at the $N$ antenna ports, respectively. 
We can now describe the input-output behavior of the radiating structure by 
\begin{align}
    \begin{bmatrix} \phv{b}_{\up{R}} \\ \phv{a}_\up{F} \end{bmatrix} =
    \underbrace{
    \begin{bmatrix}
    \oper{S}_{\up{R}_{\up{R}\up{R}}} \\
    \oper{S}_{\up{R}_{\up{F}\up{R}}}
    \end{bmatrix}
    }_{\triangleq \,\oper{S}_\up{R}} \!
    \phv{a}_{\up{R}}.
    \label{eq:matrix_SF}
\end{align}
Here, \mbox{$\oper{S}_{\up{R}_\up{RR}}:\mathbb{C}^N\rightarrow\mathbb{C}^N$} and \mbox{$\oper{S}_{\up{R}_\up{FR}}:\mathbb{C}^N\rightarrow L^2$} are linear operators. 
Both operators can be extracted from a \emph{single} full-wave EM simulation\footnote{We performed all full-wave EM simulations in this paper with Ansys HFSS~\cite{ansys_hffs}.}~\cite[Sec.~II-G]{stutz_schwan_studer_efficient_and_physically_consistent_modeling_of_reconfigurable_electromagnetic_structures}.
Since the far-field power-wave pattern~$\phv{a}_\up{F}$ is a function of the continuous direction~$(\theta,\varphi)$, the operator~$\oper{S}_{\up{R}_\up{FR}}$ is sampled at a finite number of directions, which is sufficient if this number is large enough~\cite[Thm.~2]{koelle_stutz_studer_on_the_complexity_of_electromagnetic_far_field_modeling}.

Third, the \emph{matching network} consists of the circuitry that connects the power amplifiers (PAs) to the antennas.
We model the matching network as a multiport with the input-output relation
\begin{align}
    \begin{bmatrix} \phv{b}_\up{M} \\ \phv{a}_\up{R} \end{bmatrix} =
    \underbrace{
    \begin{bmatrix}
    \mat{S}_{\up{M}_{\up{M}\up{M}}} & \mat{S}_{\up{M}_{\up{M}\up{R}}} \\
    \mat{S}_{\up{M}_{\up{R}\up{M}}} & \mat{S}_{\up{M}_{\up{R}\up{R}}}
    \end{bmatrix}
    }_{\triangleq \,\mat{S}_\up{M}}
    \begin{bmatrix} \phv{a}_\up{M} \\ \phv{b}_\up{R} \end{bmatrix}\!,
    \label{eq:matrix_SM}
\end{align}
where $\phv{a}_\up{M}\in\mathbb{C}^{N}$ and $\phv{b}_\up{M}\in\mathbb{C}^{N}$ are the circuit-theoretic power waves that enter and leave the matching network at the ports facing the RF frontend.

Fourth, the \emph{RF frontend} consists of $N$ PAs. 
We represent the PAs by Th\'evenin-equivalent circuits.
To this end, we denote the equivalent voltages and impedances by
\begin{align}
    \phv{v}_\up{Tx}
    &\triangleq
    [\phs{v}_{\up{Tx},1}\;\cdots\;\phs{v}_{\up{Tx},N}]^\T,
    \label{eq:pa_voltages}
    \\
    \mat{Z}_\up{Tx}
    &\triangleq
    \diag\big([Z_{\up{Tx},1}\;\cdots\;Z_{\up{Tx},N}]\big).
    \label{eq:pa_impedances}
\end{align}

\subsection{Input-Output Relationship}\label{sec:input_output}
The input of our model is the PA voltage vector~$\phv{v}_\up{Tx}$, and the output is the outgoing far-field power-wave pattern~$\phv{a}_\up{F}$.
Combining the behavior of the radiating structure in~\fref{eq:matrix_SF} and of the matching network in~\fref{eq:matrix_SM} with the Th\'evenin-equivalent circuits of the PAs yields~\cite[Eq.~9]{ferencikova_schwan_joint_beamforming_and_matching}
\begin{align}
    \phv{a}_\up{F}
    &=
    \mathbb{G}_{\phv{v}_\up{Tx}}^{\phv{a}_\up{F}}
    \phv{v}_\up{Tx},
    \label{eq:input_output}
\end{align}
where the \emph{gain operator}~$\mathbb{G}_{\phv{v}_\up{Tx}}^{\phv{a}_\up{F}}$ is given by
\begin{align}
    \mathbb{G}_{\phv{v}_\up{Tx}}^{\phv{a}_\up{F}}
    &\triangleq
    \oper{S}_{\up{R}_\up{FR}}
    (\mat{I}_N-\mat{L}_\up{2})^{-1}
    \mat{S}_{\up{M}_\up{RM}}
    (\mat{I}_N-\mat{L}_\up{1}-\mat{L}_\up{3})^{-1}
    \mat{K}_{\phv{v}_\up{Tx}}.
    \label{eq:gain_operator}
\end{align}
Here, we use the auxiliary matrices
\begin{align}
    \mat{K}_{\phv{v}_\up{Tx}}
    &\triangleq
    (\mat{Z}_{\up{Tx}}+R_\up{0}\mat{I}_{N})^{-1}\sqrt{R_\up{0}},
    \label{eq:defi_K}
    \\
    \mat{S}_{\up{RF}}
    &\triangleq
    (\mat{Z}_{\up{Tx}}+R_\up{0}\mat{I}_{N})^{-1}(\mat{Z}_{\up{Tx}}-R_\up{0}\mat{I}_{N}),
    \label{eq:defi_S_RF}
    \\
    \mat{L}_\up{1}
    &\triangleq
    \mat{S}_\up{RF}
    \mat{S}_{\up{M}_\up{MM}},
    \qquad
    \mat{L}_\up{2}
    \triangleq
    \mat{S}_{\up{M}_\up{RR}}
    \oper{S}_{\up{R}_\up{RR}},
    \\
    \mat{L}_\up{3}
    &\triangleq
    \mat{S}_\up{RF}
    \mat{S}_{\up{M}_\up{MR}}
    \oper{S}_{\up{R}_\up{RR}}
    \left(
    \mat{I}_{N}
    -\mat{L}_\up{2}
    \right)^{-1}
    \mat{S}_{\up{M}_\up{RM}},
\end{align}
where $R_\up{0}$ denotes the real reference impedance of the circuit-theoretic power waves.

\subsection{Gain Metrics}\label{sec:gain_metrics}

In this paper, we evaluate arrangements using three gain metrics, which are all based on the \emph{radiation intensity} 
\begin{align}
    I(\theta,\varphi)
    \triangleq
    \|\phv{a}_\up{F}(\theta,\varphi)\|_2^2
    =
    \|
    \big(
        \mathbb{G}_{\phv{v}_\up{Tx}}^{\phv{a}_\up{F}}
        \phv{v}_\up{Tx}
    \big)
    (\theta,\varphi)
    \|_2^2.
    \label{eq:radiation_intensity}
\end{align}
The radiation intensity quantifies the power that is radiated per unit solid angle into the direction~$(\theta,\varphi)$.
Additionally, the gain metrics used in this paper depend on the \emph{PA available power}, which, for a given PA voltage vector, is given by~\cite[Def.~6]{stutz_schwan_studer_efficient_and_physically_consistent_modeling_of_reconfigurable_electromagnetic_structures} 
\begin{align}
    P_\up{A} 
    \triangleq
    \frac{1}{4}\phv{v}_\up{Tx}^\He
    \Re\{\mat{Z}_\up{Tx}\}^{-1}
    \phv{v}_\up{Tx}.
    \label{eq:defi_PA}
\end{align}

The first gain metric used in this paper is the \emph{REMS gain}, which is given by~\cite[Def.~7]{stutz_schwan_studer_efficient_and_physically_consistent_modeling_of_reconfigurable_electromagnetic_structures}
\begin{align}
    G_\up{REMS}(\phv{v}_\up{Tx};\theta,\varphi)
    &\triangleq
    \frac{4\pi I(\theta,\varphi)}{P_\up{A}}.
    \label{eq:REMS_gain_defi}
\end{align}
The REMS gain compares the radiation intensity of the analyzed radiating wireless system with the radiation intensity of an isotropic antenna that radiates the entire PA available power~$P_\up{A}$.
Hence, this gain metric accounts for the directionality of the radiating structure, its ohmic losses, and the mismatch between the PAs and the rest of the wireless system.
For much of what follows, we are not interested in this mismatch and therefore assume the presence of an \emph{ideal matching network}.
A sufficient condition for ideal matching is given by\footnote{Note that the lossless and power-matched conditions in~\fref{eq:ideal_matching_network_lossless}--\fref{eq:ideal_matching_network} do not uniquely determine the matching network.}
\begin{align}
    \mat{S}_\up{M}^\He\mat{S}_\up{M}
    &=
    \mat{I}_{2N}
    &&\text{(lossless)},
    \label{eq:ideal_matching_network_lossless}
    \\
    \mat{S}_\up{in}
    &=
    \mat{S}_\up{RF}^\He
    &&\text{(power-matched)}.
    \label{eq:ideal_matching_network}
\end{align}
Here, the matrix
\begin{align}
    \mat{S}_\up{in}
    \triangleq
    \mat{S}_{\up{M}_\up{MM}}
    +
    \mat{S}_{\up{M}_\up{MR}}
    \oper{S}_{\up{R}_\up{RR}}
    (\mat{I}_N-\mat{L}_\up{2})^{-1}
    \mat{S}_{\up{M}_\up{RM}}
    \label{eq:S_in}
\end{align}
describes the scattering parameters seen by the PAs.\footnote{For~$\mat{Z}_\up{Tx}=R_\up{0}\mat{I}_N$ and a lossless matching network, the power-matched condition simplifies to~\mbox{$\mat{S}_{\up{M}_\up{RR}}=\oper{S}_{\up{R}_\up{RR}}^\He$} (cf.~\cite[Eq.~4]{nie_hochwald_stauffer_systematic_design_of_large_scale_multiport_decoupling_networks}).}
As we derive in~\fref{app:proofs}, with an ideal matching network, the REMS gain is equal to the second gain metric used in this paper, the \emph{radiating gain}~\cite[Def.~2]{ferencikova_schwan_joint_beamforming_and_matching}
\begin{align}
    G_\up{R}(\phv{a}_\up{R};\theta,\varphi)
    &=
    G_\up{REMS}(\phv{v}_\up{Tx};\theta,\varphi)
    \big|_{\up{ideal matching network}}
    \label{eq:defi_G_R_ideal}
    \\
    &=
    \frac{4\pi I(\theta,\varphi)}{P_\up{R}}
    \label{eq:defi_G_R_power}
    \\
    &=
    4\pi
    \frac{
    \|
    \big(
        \oper{S}_{\up{R}_\up{FR}}
        \phv{a}_\up{R}
    \big)
    (\theta,\varphi)
    \|_2^2}
    {
    \phv{a}_\up{R}^\He
    \big(\mat{I}_N-\oper{S}_{\up{R}_\up{RR}}^\He\oper{S}_{\up{R}_\up{RR}}\big)
    \phv{a}_\up{R}},
    \label{eq:defi_G_R}
\end{align}
where
\begin{align}
    P_\up{R}
    \triangleq
    \|\phv{a}_\up{R}\|_2^2
    -
    \|\phv{b}_\up{R}\|_2^2
    =
    \phv{a}_\up{R}^\He
    \big(\mat{I}_N-\oper{S}_{\up{R}_\up{RR}}^\He\oper{S}_{\up{R}_\up{RR}}\big)
    \phv{a}_\up{R}
    \label{eq:defi_PR}
\end{align}
is the power that the radiating structure accepts, and the power waves~$\phv{a}_\up{R}$ are related to the PA voltage vector~$\phv{v}_\up{Tx}$ via
\begin{align}
    \phv{a}_\up{R}
    =
    (\mat{I}_N-\mat{L}_\up{2})^{-1}
    \mat{S}_{\up{M}_\up{RM}}
    (\mat{I}_N-\mat{L}_\up{1}-\mat{L}_\up{3})^{-1}
    \mat{K}_{\phv{v}_\up{Tx}}
    \phv{v}_\up{Tx}.
    \label{eq:antenna_excitation}
\end{align}

We define the excitations that maximize the REMS gain and the radiating gain in the direction~$(\theta,\varphi)$ as\footnote{Both problems are Rayleigh-quotient maximizations, whose solutions are well known~\cite{li_rayleigh_quotient_based_optimization}; see, in particular,~\cite[Sec.~III-B]{ferencikova_schwan_joint_beamforming_and_matching}.}
\begin{align}
    \hat{\phv{v}}_\up{Tx}(\theta,\varphi)
    &\in
    \argmax_{\phv{v}_\up{Tx}\in\mathbb{C}^N}
    G_\up{REMS}(\phv{v}_\up{Tx};\theta,\varphi),
    \label{eq:optimal_v_Tx}
    \\
    \hat{\phv{a}}_\up{R}(\theta,\varphi)
    &\in
    \argmax_{\phv{a}_\up{R}\in\mathbb{C}^N}
    G_\up{R}(\phv{a}_\up{R};\theta,\varphi),
    \label{eq:optimal_a_R}
\end{align}
and introduce the shorthand notation
\begin{align}
    \hat{G}_\up{REMS}(\theta,\varphi)
    &\triangleq
    G_\up{REMS}(\hat{\phv{v}}_\up{Tx}(\theta,\varphi);\theta,\varphi),
    \label{eq:simple_G_REMS}
    \\
    \hat{G}_\up{R}(\theta,\varphi)
    &\triangleq
    G_\up{R}(\hat{\phv{a}}_\up{R}(\theta,\varphi);\theta,\varphi).
    \label{eq:simple_G_R}
\end{align}

\begin{rem}
    By~\cite[Rem.~2]{ferencikova_schwan_joint_beamforming_and_matching},~\mbox{$\hat{G}_{\up{REMS}}(\theta,\varphi) \leq \hat{G}_{\up{R}}(\theta,\varphi)$}, with equality if an ideal matching network is used (cf.~\fref{app:proofs}).
    Moreover, as detailed in~\cite[Rems.~3 and~4]{ferencikova_schwan_joint_beamforming_and_matching}, while~$\hat{G}_{\up{REMS}}(\theta,\varphi)$ characterizes the performance of the whole wireless system,~$\hat{G}_{\up{R}}(\theta,\varphi)$ characterizes the performance of the radiating structure alone.
\end{rem}

The third and final gain metric used in this paper is the \emph{array gain}, which quantifies how much multiple antennas improve the signal power in a given direction.
Since we only consider arrangements in which all antennas lie in the~$xy$-plane, we are primarily interested in the directions in this plane, i.e., the directions with~$\theta=\pi/2$ and~$\varphi\in[0,2\pi)$.
To account for this fact, in this paper, we define the array gain as\footnote{Note that the definition of the array gain used here differs from similar definitions in the literature, such as the transmit array gain in~\cite[Eq.~110]{ivrlac_nossek_toward_a_circuit_theory_of_communication}.} 
\begin{align}
    \mathcal{A}(\varphi)
    \triangleq
    \frac{\hat{G}_\up{REMS}(\pi/2,\varphi)}{G_\up{ref}},
    \label{eq:array_gain}
\end{align}
where
\begin{align}
    G_\up{ref}
    \triangleq
    \frac{1}{2\pi}\int_{0}^{2\pi}
    \hat{G}_\up{R}(\pi/2,\varphi)\big|_{N=1}
    \,\mathrm{d}\varphi
    \label{eq:single_antenna_gain}
\end{align}
is the \emph{reference gain}, which is the mean radiating gain of a single antenna over all directions in the $xy$-plane.

If the antennas are uncoupled,\footnote{In practice, antennas are only approximately uncoupled.} ideally matched, and \emph{omnidirectional},\footnote{We call an antenna omnidirectional if its outgoing far-field power-wave pattern~$\phv{a}_\up{F}$ is independent of the azimuthal angle~$\varphi$.} then one can show that the array gain is given by~$\mathcal{A}(\varphi)=N$, which we use as a theoretical reference.
For omnidirectional and ideally matched antennas, an array gain above~$N$ therefore indicates that the arrangement benefits from mutual coupling. 

%%%%%%%%%%%%%%%%%%%%%%%%%%%%%%%%%%%%%%%%%%%%%%%%%%%%%%%%%%%
%% Analytic Model and Proposed Method
%%%%%%%%%%%%%%%%%%%%%%%%%%%%%%%%%%%%%%%%%%%%%%%%%%%%%%%%%%%

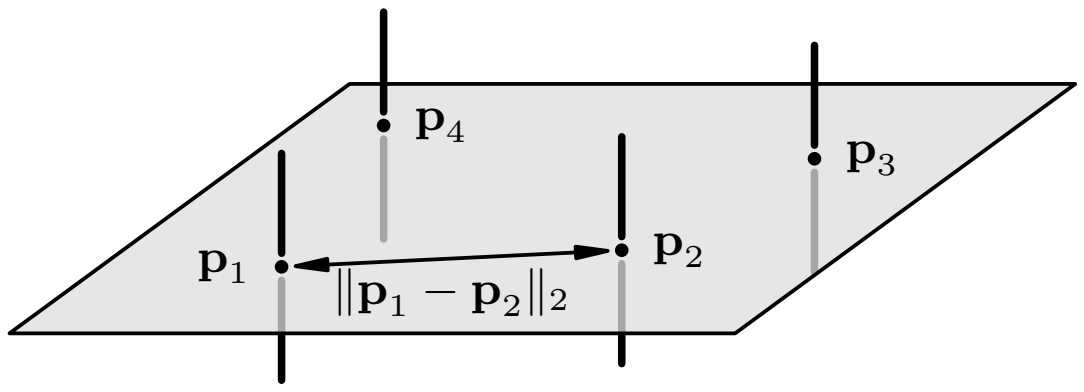
\begin{figure}[t]
    \centering
    \begin{tikzpicture}

% ---------------------------------------------------------------------------%
% -- Parameters (all lengths in drawing units of the 3D view) -------------- %
% ---------------------------------------------------------------------------%

% four z-oriented dipoles with their feed points p_1, ..., p_4 in the
% xy-plane (oblique view, not to scale)
\def\dpX{32}        % size of the drawn plane in x
\def\dpY{30}        % size of the drawn plane in y
\def\dpL{5}         % dipole half length
\def\dpGap{1.2}     % feed gap of the dipoles
\def\dpP{8/8, 22/10, 25/21, 4/25}   % dipole positions x/y in the plane (p_1, ..., p_4)

% oblique projection: x to the right, y (depth) up-right, z up
\tikzset{dp3d/.style={x={(1.5mm,0mm)}, y={(0.75mm,0.55mm)}, z={(0mm,1.5mm)}}}

% ---------------------------------------------------------------------------%
% -- Actual figure --------------------------------------------------------- %
% ---------------------------------------------------------------------------%

% origin: front left corner of the plane
\tikzset{myfig/.pic={
  \begin{scope}[dp3d, font=\small]

    % feed points p_1, ..., p_4
    \foreach \px/\py [count=\n] in \dpP {
        \coordinate (dp\n) at (\px, \py, 0);
    }

    % xy-plane, drawn as if semi-transparent: the lower dipole arms are drawn
    % first, the opaque plane covers them, and the parts behind the plane are
    % redrawn lighter (no fill opacity: \tdPrintFig measures the pic with an
    % invisible copy, which a fill opacity would make visible again)
    \def\dpPlane{(0, 0, 0) -- (\dpX, 0, 0) -- (\dpX, \dpY, 0) -- (0, \dpY, 0) -- cycle}
    \foreach \px/\py in \dpP {
        \draw[td/wide] (\px, \py, -\dpL) -- (\px, \py, -\dpGap/2);
    }
    \fill[black!10] \dpPlane;
    \begin{scope}
        \clip \dpPlane;
        \foreach \px/\py in \dpP {
            \draw[td/wide, black!35] (\px, \py, -\dpL) -- (\px, \py, -\dpGap/2);
        }
    \end{scope}
    \draw[td/narrow, line join=round] \dpPlane;

    % distance between the first two dipoles
    \draw[td/narrow, td/dim arrows, shorten <=0.8mm, shorten >=0.8mm]
        (dp1) -- (dp2)
        node[pos=0.5, anchor=north, inner sep=1.5pt]
            {$\|\vect{p}_1-\vect{p}_2\|_2$};

    % upper dipole arms and feed points
    \foreach \px/\py in \dpP {
        \draw[td/wide] (\px, \py, \dpGap/2) -- (\px, \py, \dpL);
        \fill (\px, \py, 0) circle[radius=0.45mm];
    }

    % -- labels ------------------------------------------------------------ %

    \node[anchor=east] at ([xshift=-0.8mm]dp1) {$\vect{p}_1$};
    \node[anchor=west] at ([xshift=0.8mm]dp2)  {$\vect{p}_2$};
    \node[anchor=west] at ([xshift=0.8mm]dp3)  {$\vect{p}_3$};
    \node[anchor=west] at ([xshift=0.8mm]dp4)  {$\vect{p}_4$};
  \end{scope}
}}

% ---------------------------------------------------------------------------%
% -- Print out ------------------------------------------------------------- %
% ---------------------------------------------------------------------------%

\tdPrintFig[padding=0.5mm, width=\columnwidth]{myfig}

\end{tikzpicture}
\caption{Four $z$-oriented dipoles with their feed points at the positions~$\vect{p}_1,\dots,\vect{p}_4$ in the $xy$-plane. The coupling between two dipoles depends only on the distance between them, e.g.,~$\|\vect{p}_1-\vect{p}_2\|_2$.}
\label{fig:dipole_positions}
\end{figure}

\section{Arranging Minimum-Scattering Antennas}\label{sec:arranging_minimum_scattering_antennas}

In this section, we introduce our method for arranging physically realizable antennas that can be approximated as minimum-scattering antennas with the goal of maximizing their array gain.
To this end, we first address how the array gain~$\mathcal{A}(\varphi)$ of a given arrangement can be evaluated efficiently.
In general, this evaluation requires a full-wave EM simulation or even real-world measurements, both of which are time-consuming when a large number of arrangements must be evaluated.
For arrays of minimum-scattering antennas, in contrast, the evaluation can be sped up significantly, as we demonstrate next.

\begin{defi}[Minimum-Scattering Antenna]
    \label{defi:minimum_scattering_antenna}
    An antenna is called a \emph{minimum-scattering antenna} if there exists a purely reactive termination of its port(s) for which it is electromagnetically \emph{invisible}, i.e., for which it does not scatter any incident field.
\end{defi}

We furthermore need the following special case of a minimum-scattering antenna.

\begin{defi}[Canonical Minimum-Scattering Antenna]
    \label{defi:canonical_minimum_scattering_antenna}
    A minimum-scattering antenna is called a \emph{canonical minimum-scattering antenna} if it is electromagnetically invisible when its port(s) are open-circuited.
\end{defi}

Specifically, we consider an array of identical minimum-scattering antennas that are equally oriented and placed in the $xy$-plane (cf.~\fref{fig:dipole_positions}), and whose outgoing far-field power-wave pattern~$\phv{a}_\up{F}$ is omnidirectional.\footnote{The technique proposed in the following can be generalized to identical but arbitrarily positioned and oriented antennas with non-omnidirectional patterns. In particular, as long as the considered antennas are minimum-scattering antennas, the mutual coupling between any two antennas depends only on these two antennas and not on the remaining antennas.}
We proceed in four steps: First, we show how $\mathcal{A}(\varphi)$ can be evaluated for canonical minimum-scattering antennas. Second, we show how general minimum-scattering antennas can be mathematically transformed into canonical ones. Third, we show how the required parameters can be obtained from full-wave EM simulations of physically realizable antennas. 
Finally, building on these steps, we optimize the arrangement. 

\subsection{The Array Gain of Canonical Minimum-Scattering Antennas}\label{sec:array_gain_canonical_minimum_scattering_antenna}

Let us assume, for a moment, that the considered antennas are, in addition, canonical minimum-scattering antennas.
For such antennas, the impedance matrix~$\mat{Z}_\up{R}\in\mathbb{C}^{N\times N}$ of the radiating structure\footnote{The impedance matrix can be computed from the scattering parameters as $\mat{Z}_\up{R}=R_\up{0}(\mat{I}_N+\oper{S}_{\up{R}_\up{RR}})(\mat{I}_N-\oper{S}_{\up{R}_\up{RR}})^{-1}$.} satisfies~\cite{wasylkiwskyj_kahn_theory_of_mutual_coupling_among_minimum_scattering_antennas},~\cite[Eq.~109]{ivrlac_nossek_toward_a_circuit_theory_of_communication}
% identical canonical minimum-scattering antennas
% Z_R: impedance matrix, R_r: radiation resistance, R_d: dissipation resistance of each antenna
\begin{align}
    \Re\{\mat{Z}_\up{R}\}
    =
    R_\up{r}\,\mat{C}+R_\up{d}\,\mat{I}_N,
    \label{eq:real_part_impedance}
\end{align}
where $R_\up{r}$ and~$R_\up{d}$ are the \emph{radiation resistance} and the \emph{dissipation resistance} of a single antenna, respectively, and $\mat{C}\in\mathbb{R}^{N\times N}$ is the \emph{coupling matrix}.
Since the antennas are equally oriented and omnidirectional, the entries of the coupling matrix depend only on the distances between the antennas according to
% antenna positions p_1,...,p_N in R^3 (in the xy-plane)
\begin{align}
    [\mat{C}]_{m,n}
    \triangleq
    c\big(k\|\vect{p}_m-\vect{p}_n\|_2\big),
    \label{eq:coupling_matrix}
\end{align}
where the \emph{coupling function}~$c(\cdot)$ is the normalized mutual resistance between two antennas and $\vect{p}_n\in\mathbb{R}^3$ is the position of the $n$th antenna.

\begin{figure}[t]
    \centering
    \subfloat[feed at the SMA connector]{\begin{tikzpicture}

% ---------------------------------------------------------------------------%
% -- Parameters (all lengths in mm) ---------------------------------------- %
% ---------------------------------------------------------------------------%

% side view of a monopole above a ground plane, fed from below by an SMA
% connector, cut along the monopole axis (not to scale)
% counterpart of tikzfigs/monopole_line/monopole_line.tex, which moves the feed
% by a transmission line; keep the parameters of both files the same
\def\mpH{14}        % monopole height above the ground plane
\def\mpR{0.8}       % monopole radius (= inner conductor)
\def\mpG{16}        % half width of the ground plane
\def\mpT{1.2}       % ground plane thickness
\def\mpBrk{0.9}     % break line at the ends of the ground plane: sideways swing
\def\mpBrkE{0.45}   % ... and overshoot above and below the plate
\pgfmathsetmacro{\mpBrkX}{\mpG-0.3}       % ... and its position
\def\mpD{2}         % radius of the dielectric (= hole in the ground plane)
\def\mpFw{6}        % half width of the SMA flange
\def\mpFt{1.5}      % thickness of the SMA flange
\def\mpBw{3.5}      % half width of the SMA barrel
\def\mpBl{6}        % length of the SMA barrel
\def\mpTL{7}        % length of the transmission line (only reserved here)
\def\mpDim{6}       % monopole axis -> dimension line
\pgfmathsetmacro{\mpYf}{-\mpT-\mpFt}      % flange bottom = barrel top
\pgfmathsetmacro{\mpYb}{\mpYf-\mpBl}      % SMA bottom = transmission line top
\pgfmathsetmacro{\mpYc}{\mpYb-\mpTL}      % bottom end of the transmission line

% colors, defined inside the tikzpicture, since the standalone package skips
% the preamble when this file is \input into the paper
\colorlet{mpmetal}{black!20}
\colorlet{mpdiel}{white}
\definecolor{mpport}{HTML}{3B7DD8}      % feed, same blue as the lumped port
                                        % in the pixel figures

% ---------------------------------------------------------------------------%
% -- Actual figure --------------------------------------------------------- %
% ---------------------------------------------------------------------------%

% origin: monopole axis, top of the ground plane
\tikzset{myfig/.pic={
  \begin{scope}[x=1mm, y=1mm, font=\small]

    % ground plane, with a hole for the dielectric
    % each outer end is closed by a break line (thin freehand line of a short
    % break in a technical drawing), which shows that the ground plane continues
    \foreach \mpS in {-1, 1} {
      \def\mpBrkPath{({\mpS*\mpBrkX}, \mpBrkE)
          .. controls ({\mpS*(\mpBrkX+\mpBrk)}, {\mpBrkE-(\mpT+2*\mpBrkE)/3})
                  and ({\mpS*(\mpBrkX-\mpBrk)}, {\mpBrkE-2*(\mpT+2*\mpBrkE)/3})
          .. ({\mpS*\mpBrkX}, {-\mpT-\mpBrkE})}
      \begin{pgfinterruptboundingbox}
        \begin{scope}
          \clip ({\mpS*(\mpD-0.5)}, \mpBrkE) -- \mpBrkPath
              -- ({\mpS*(\mpD-0.5)}, {-\mpT-\mpBrkE}) -- cycle;
          \filldraw[td/narrow, fill=mpmetal]
              ({\mpS*\mpD}, -\mpT) rectangle ({\mpS*(\mpG+3)}, 0);
        \end{scope}
        \draw[td/narrow] \mpBrkPath;
      \end{pgfinterruptboundingbox}
    }
    \path (-\mpG, -\mpT) rectangle (\mpG, 0);   % keeps the size of the figure

    % SMA connector: flange and barrel (outer conductor)
    \filldraw[td/narrow, fill=mpmetal, line join=miter]
        (-\mpFw, -\mpT) -- (\mpFw, -\mpT) -- (\mpFw, \mpYf) -- (\mpBw, \mpYf)
        -- (\mpBw, \mpYb) -- (-\mpBw, \mpYb) -- (-\mpBw, \mpYf)
        -- (-\mpFw, \mpYf) -- cycle;

    % dielectric, from the bottom end of the SMA connector through the hole in
    % the ground plane
    \filldraw[td/narrow, fill=mpdiel] (-\mpD, \mpYb) rectangle (\mpD, 0);

    % feed at the bottom end of the SMA connector, between the inner and the
    % outer conductor
    \filldraw[td/narrow, fill=mpport!35] (-\mpD, \mpYb) rectangle (\mpD, \mpYb+1);

    % monopole = inner conductor of the SMA connector
    \filldraw[td/narrow, fill=mpmetal] (-\mpR, \mpYb+1) rectangle (\mpR, \mpH);

    % -- labels, left of the axis ------------------------------------------ %

    % monopole
    \node[anchor=east] at (-4.5, {0.6*\mpH}) {monopole};
    \tdLabelLine{(0, {0.7*\mpH})}{(-4.3, {0.6*\mpH+0.2})}{-0.1}

    % ground plane: label above the plate
    \node[anchor=east] at (-5, 4.5) {ground plane};
    \tdLabelLine{(-3.5, {-\mpT/2})}{(-4.8, 4.3)}{-0.1}

    % SMA connector
    \node[anchor=east, align=right] at (-6, {\mpYb+3.5}) {SMA\\connector};
    \tdLabelLine{(-\mpBw+0.8, {\mpYf-2})}{(-5.8, {\mpYb+4.2})}{0.1}

    % feed: label left of the bottom end of the SMA connector
    \node[anchor=east] at (-6, {\mpYb-3}) {feed};
    \tdLabelLine{(-1, {\mpYb+0.5})}{(-5.8, {\mpYb-2.8})}{0.1}

    % -- reserved space ---------------------------------------------------- %

    % invisible copy of the label of monopole_line.tex and its bottom edge, so both
    % figures have the same size and their ground planes line up side by side
    \node[anchor=east, align=right] at (-6, {\mpYc+1+\mpTL/2})
        {\phantom{lossless}\\\phantom{transmission}\\\phantom{line}};
    \path (0, {\mpYc-0.3});    % common bottom edge, just below the line
  \end{scope}
}}

% ---------------------------------------------------------------------------%
% -- Print out ------------------------------------------------------------- %
% ---------------------------------------------------------------------------%

\tdPrintFig[padding=0.5mm, width=0.49\columnwidth]{myfig}

\end{tikzpicture}}
    \hfill
    \subfloat[feed moved by a transmission line]{\begin{tikzpicture}

% ---------------------------------------------------------------------------%
% -- Parameters (all lengths in mm) ---------------------------------------- %
% ---------------------------------------------------------------------------%

% side view of a monopole above a ground plane, fed from below by an SMA
% connector and a coaxial transmission line, cut along the monopole axis (not
% to scale); the transmission line loads the antenna port with a reactance
% counterpart of tikzfigs/monopole/monopole.tex, which has the feed at the SMA
% connector; keep the parameters of both files the same
\def\mpH{14}        % monopole height above the ground plane
\def\mpR{0.8}       % monopole radius (= inner conductor)
\def\mpG{16}        % half width of the ground plane
\def\mpT{1.2}       % ground plane thickness
\def\mpBrk{0.9}     % break line at the ends of the ground plane: sideways swing
\def\mpBrkE{0.45}   % ... and overshoot above and below the plate
\pgfmathsetmacro{\mpBrkX}{\mpG-0.3}       % ... and its position
\def\mpD{2}         % radius of the dielectric (= hole in the ground plane)
\def\mpFw{6}        % half width of the SMA flange
\def\mpFt{1.5}      % thickness of the SMA flange
\def\mpBw{3.5}      % half width of the SMA barrel
\def\mpBl{6}        % length of the SMA barrel
\def\mpTL{7}        % length of the transmission line
\def\mpDim{6}       % monopole axis -> dimension line
\pgfmathsetmacro{\mpYf}{-\mpT-\mpFt}      % flange bottom = barrel top
\pgfmathsetmacro{\mpYb}{\mpYf-\mpBl}      % SMA bottom = transmission line top
\pgfmathsetmacro{\mpYc}{\mpYb-\mpTL}      % bottom end of the transmission line

% colors, defined inside the tikzpicture, since the standalone package skips
% the preamble when this file is \input into the paper
\colorlet{mpmetal}{black!20}
\colorlet{mpdiel}{white}
\definecolor{mpport}{HTML}{3B7DD8}      % feed, same blue as the lumped port
                                        % in the pixel figures

% ---------------------------------------------------------------------------%
% -- Actual figure --------------------------------------------------------- %
% ---------------------------------------------------------------------------%

% origin: monopole axis, top of the ground plane
\tikzset{myfig/.pic={
  \begin{scope}[x=1mm, y=1mm, font=\small]

    % ground plane, with a hole for the dielectric
    % each outer end is closed by a break line (thin freehand line of a short
    % break in a technical drawing), which shows that the ground plane continues
    \foreach \mpS in {-1, 1} {
      \def\mpBrkPath{({\mpS*\mpBrkX}, \mpBrkE)
          .. controls ({\mpS*(\mpBrkX+\mpBrk)}, {\mpBrkE-(\mpT+2*\mpBrkE)/3})
                  and ({\mpS*(\mpBrkX-\mpBrk)}, {\mpBrkE-2*(\mpT+2*\mpBrkE)/3})
          .. ({\mpS*\mpBrkX}, {-\mpT-\mpBrkE})}
      \begin{pgfinterruptboundingbox}
        \begin{scope}
          \clip ({\mpS*(\mpD-0.5)}, \mpBrkE) -- \mpBrkPath
              -- ({\mpS*(\mpD-0.5)}, {-\mpT-\mpBrkE}) -- cycle;
          \filldraw[td/narrow, fill=mpmetal]
              ({\mpS*\mpD}, -\mpT) rectangle ({\mpS*(\mpG+3)}, 0);
        \end{scope}
        \draw[td/narrow] \mpBrkPath;
      \end{pgfinterruptboundingbox}
    }
    \path (-\mpG, -\mpT) rectangle (\mpG, 0);   % keeps the size of the figure

    % SMA connector: flange and barrel (outer conductor)
    \filldraw[td/narrow, fill=mpmetal, line join=miter]
        (-\mpFw, -\mpT) -- (\mpFw, -\mpT) -- (\mpFw, \mpYf) -- (\mpBw, \mpYf)
        -- (\mpBw, \mpYb) -- (-\mpBw, \mpYb) -- (-\mpBw, \mpYf)
        -- (-\mpFw, \mpYf) -- cycle;

    % transmission line: outer conductor, as wide as the SMA barrel
    \filldraw[td/narrow, fill=mpmetal]
        (-\mpBw, \mpYc) rectangle (\mpBw, \mpYb);

    % dielectric, from the bottom end of the transmission line through the
    % hole in the ground plane
    \filldraw[td/narrow, fill=mpdiel] (-\mpD, \mpYc) rectangle (\mpD, 0);

    % feed at the bottom end of the transmission line, between the inner and
    % the outer conductor
    \filldraw[td/narrow, fill=mpport!35] (-\mpD, \mpYc) rectangle (\mpD, \mpYc+1);

    % monopole = inner conductor of the SMA connector and transmission line
    \filldraw[td/narrow, fill=mpmetal] (-\mpR, \mpYc+1) rectangle (\mpR, \mpH);

    % -- dimension, right of the axis (value set upright) ------------------ %

    % length of the transmission line
    \tdDim{(\mpBw, \mpYb)}{(\mpBw, \mpYc)}{(\mpDim, \mpYb)}{(\mpDim, \mpYc)}
          {north}{}
    \node[anchor=west] at (\mpDim+0.3, {(\mpYb+\mpYc)/2}) {$\psi$};

    % -- labels, left of the axis ------------------------------------------ %

    % only the part that is not in monopole.tex is labeled here

    % lossless transmission line
    \node[anchor=east, align=right] at (-6, {\mpYc+1+\mpTL/2}) {lossless\\transmission\\line};
    \tdLabelLine{({-(\mpD+\mpBw)/2}, {\mpYc+1+\mpTL/2})}{(-5.8, {\mpYc+1.2+\mpTL/2})}{0.1}

    % -- reserved space ---------------------------------------------------- %

    % invisible copy of the label of monopole.tex that sets the size (ground
    % plane: left edge) and the bottom edge, so both figures have the same size
    % and their antennas line up side by side
    \node[anchor=east] at (-5, 4.5) {\phantom{ground plane}};
    \path (0, {\mpYc-0.3});    % common bottom edge, just below the line
  \end{scope}
}}

% ---------------------------------------------------------------------------%
% -- Print out ------------------------------------------------------------- %
% ---------------------------------------------------------------------------%

\tdPrintFig[padding=0.5mm, width=0.49\columnwidth]{myfig}

\end{tikzpicture}}
\caption{Illustration of a monopole antenna above a ground plane, fed from below through an SMA connector: (a)~with the feed at the SMA connector and (b)~with the feed moved by a lossless transmission line of electrical length~$\psi$, which loads the antenna port with a reactance so that the antenna can be approximated as a canonical minimum-scattering antenna.}
\label{fig:monopole}
\end{figure}
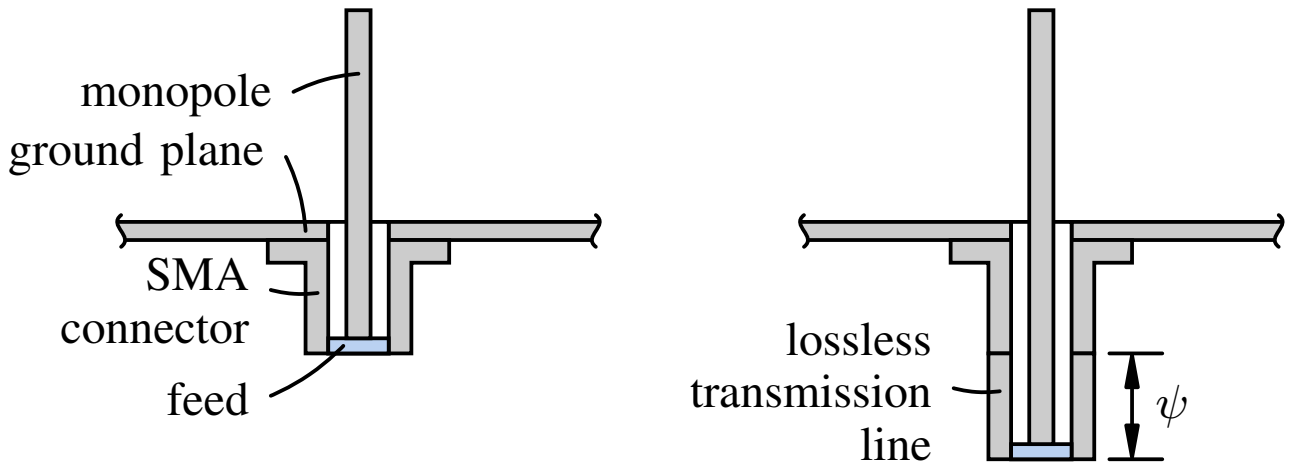

Assuming an ideal matching network and generalizing~\cite[Eq.~111]{ivrlac_nossek_toward_a_circuit_theory_of_communication} to arbitrary array geometries, the array gain~$\mathcal{A}(\varphi)$ is given by
\begin{align}
    \mathcal{A}(\varphi)
    =
    \Big(1+\frac{R_\up{d}}{R_\up{r}}\Big)\,
    \vect{s}(\pi/2,\varphi)^\He
    \Big(\mat{C}+\frac{R_\up{d}}{R_\up{r}}\mat{I}_N\Big)^{-1}
    \vect{s}(\pi/2,\varphi),
    \raisetag{30pt}
    \label{eq:array_gain_model}
\end{align}
where, for all~$n\in\{1,\dots,N\}$,
\begin{align}
    [\vect{s}(\theta,\varphi)]_n
    \triangleq
    e^{-jk\,\vect{p}_n^\T\hat{\vect{r}}(\theta,\varphi)}.
    \label{eq:steering_vector}
\end{align}
Hence, the array gain depends only on the antenna positions, and evaluating~$\mathcal{A}(\varphi)$ for a given arrangement is fast once the coupling function and the ratio~$R_\up{d}/R_\up{r}$ are known.

\begin{rem}
    The coupling function should not be confused with the scattering parameters between antenna ports (e.g.,~$S_{21}$), which are commonly used to quantify mutual coupling.
    The scattering parameters describe how a signal passes from the port of one antenna to the port of another when all ports are terminated with the reference impedance~$R_\up{0}$, whereas the coupling function describes how the radiation of the antennas is coupled when all ports are open-circuited. 
    In particular, the coupling function can be zero even if the scattering parameters between the ports are not.
\end{rem}

\subsection{Transforming General Minimum-Scattering Antennas to Canonical Minimum-Scattering Antennas}\label{sec:transforming_general_minimum_scattering_antennas}

We now drop the assumption that the considered antennas are canonical and show how general minimum-scattering antennas can be mathematically transformed into canonical minimum-scattering antennas.
A general minimum-scattering antenna is invisible when its port is terminated with a specific reactance (cf.~\fref{defi:minimum_scattering_antenna}), whereas a canonical minimum-scattering antenna is invisible when its port is open-circuited (cf.~\fref{defi:canonical_minimum_scattering_antenna}).
A lossless transmission line that is open-circuited at its end acts as a reactance whose value depends on the electrical length~$\psi$ of the line.
Hence, we mathematically extend each antenna port by a lossless transmission line with characteristic impedance~$R_\up{0}$ and a suitable electrical length~$\psi$, and we regard the end of this line as the new antenna port.
The antenna with the new port is invisible when open-circuited and is therefore a canonical minimum-scattering antenna.
\Fref{fig:monopole} illustrates this process for a monopole antenna.
This extension results in the following transformed scattering operator:
% canonical ports: every port extended by a lossless line of electrical length psi (reference impedance R_0)
\begin{align}
    \tilde{\oper{S}}_{\up{R}_\up{RR}}
    \triangleq
    e^{-j2\psi}\,\oper{S}_{\up{R}_\up{RR}}.
    \label{eq:canonical_S}
\end{align}

\subsection{Parameter Estimation from Full-Wave Simulations}\label{sec:parameter_estimation}

To evaluate the array gain~$\mathcal{A}(\varphi)$ using~\fref{eq:array_gain_model}, we need (i) the electrical length~$\psi$ of the transmission line, (ii) the coupling function~$c(\cdot)$, and (iii) the resistance ratio~$R_\up{d}/R_\up{r}$.
In the following, we show how to estimate these parameters from full-wave EM simulations of physically realizable antennas. 

\subsubsection{Electrical Length $\psi$}

We select the electrical length~$\psi$ that minimizes the \emph{scattering cross section} of a single antenna whose transmission line is open-circuited at its end.
The scattering cross section is the power that the antenna scatters normalized by the power density of the incident plane wave, and we obtain it from a full-wave EM simulation of a single antenna that is illuminated by a plane wave. 

\subsubsection{Coupling Function $c(\cdot)$}

For a few special cases, the coupling function can be calculated analytically. 
As an example, for $z$-oriented Hertzian dipoles, we have~\cite{yordanov_ivrlac_russer_nossek_arrays_of_isotropic_radiators}
\begin{align}
    c_\up{Hertz}(kd)
    \triangleq
    \frac{3}{2}\bigg(
    \frac{\sin(kd)}{kd}
    +\frac{\cos(kd)}{(kd)^2}
    -\frac{\sin(kd)}{(kd)^3}
    \bigg),
    \label{eq:coupling_function_hertz}
\end{align}
where $d$ is the distance between two antennas.

In general, the coupling function cannot be calculated analytically and has to be estimated from full-wave EM simulations.
To this end, we simulate two antennas with different spacings~$d$ and compute the impedance matrix~$\mat{Z}_\up{R}$ from the transformed operator~$\tilde{\oper{S}}_{\up{R}_\up{RR}}$ in~\fref{eq:canonical_S}.
Since, typically,~$R_\up{d}\ll R_\up{r}$, we use the approximation~$R_\up{d}=0$, for which~\fref{eq:real_part_impedance} yields
\begin{align}
    c(kd)
    \approx
    \frac{[\Re\{\mat{Z}_\up{R}\}]_{1,2}}
    {\sqrt{[\Re\{\mat{Z}_\up{R}\}]_{1,1}\,[\Re\{\mat{Z}_\up{R}\}]_{2,2}}}.
    \label{eq:normalized_mutual_resistance}
\end{align}
Evaluating this expression for all simulated spacings yields samples of the coupling function, to which we fit the parametrization\footnote{Simplifying the general expression for the normalized mutual resistance in~\cite[Eq.~42]{vaughan_andersen_antenna_diversity_in_mobile_communications} to the case considered here (identical, equally oriented antennas in the $xy$-plane with omnidirectional patterns) yields an expansion of this form. Note that the case~$Q=0$ corresponds to an isotropic radiator, and the coupling function~$c_\up{Hertz}$ of the Hertzian dipole corresponds to~$Q=1$ and~$\alpha_1=-1/2$.}
% general coupling function (j_q: spherical Bessel function of the first kind of order q, alpha_q: real coefficients)
\begin{align}
    c(kd)
    =
    j_0(kd)+\sum_{q=1}^{Q}\alpha_q\,j_{2q}(kd),
    \label{eq:coupling_function_general}
\end{align}
where $j_q$ is the spherical Bessel function of the first kind of order~$q$~\cite[Eq.~10.47.3]{olver_lozier_boisvert_clark_nist_handbook_of_mathematical_functions}, and $\alpha_q\in\mathbb{R}$, $q=1,\dots,Q$, are the coefficients that we fit.\footnote{Because the simulation results are not exact, the fit can yield coefficients~$\alpha_q$ for which the coupling matrix~$\mat{C}$ is not positive semidefinite for some arrangements, which is physically impossible because the antennas would then radiate negative power for certain excitations.
To prevent this, we constrain the coefficients~$\alpha_q$ in the fit such that~$\mat{C}$ is positive semidefinite for every arrangement.}

\subsubsection{Resistance Ratio $R_\up{d}/R_\up{r}$}

The ratio~$R_\up{d}/R_\up{r}$ is too small to be extracted reliably from full-wave EM simulations of two antennas.
However, the losses become more dominant when more antennas are placed with a small spacing.
We therefore simulate multiple antennas that are arranged in a line and vary their spacing.
We then select the ratio~$R_\up{d}/R_\up{r}$ for which the predicted array gain~$\mathcal{A}(\varphi)$ in~\fref{eq:array_gain_model} best matches the simulated array gain.

\subsection{Optimizing the Antenna Arrangement}\label{sec:optimization_method}

The techniques described in~\fref{sec:arranging_minimum_scattering_antennas}---in particular~\fref{eq:array_gain_model}---yield the exact array gain~$\mathcal{A}(\varphi)$ whenever the analyzed antennas are minimum-scattering antennas.
However, physically realizable antennas are typically only approximately minimum-scattering antennas, so these techniques, in general, yield only an approximation of their actual array gain.
In what follows, we therefore refer to the value obtained from~\fref{eq:array_gain_model} as the \emph{minimum-scattering approximation} of the array gain.
We now use this minimum-scattering approximation of~$\mathcal{A}(\varphi)$ to optimize the arrangement of the antennas.
Concretely, we exploit the fact that the function in~\fref{eq:array_gain_model} is differentiable with respect to the antenna positions, which allows us to optimize them with a gradient-based method.
Our goal is to maximize the minimum array gain over all directions in the $xy$-plane.
To this end, we collect the antenna positions in the matrix~$\mat{P}\triangleq[\vect{p}_1\;\cdots\;\vect{p}_N]\in\mathbb{R}^{3\times N}$.
Furthermore, since we can evaluate the array gain only for a finite number of directions, we approximate the minimum over all directions in the $xy$-plane by the minimum over a finite number of samples.
Specifically, we sample the array gain at~$\Phi\in\mathbb{N}$ equally spaced azimuthal angles~$\varphi_1,\dots,\varphi_{\Phi}$ and collect the samples in the vector~$\vect{x}(\mat{P})\triangleq[\mathcal{A}(\varphi_1)\;\cdots\;\mathcal{A}(\varphi_{\Phi})]^\T$.
The minimum of the entries of~$\vect{x}(\mat{P})$ is not differentiable with respect to the antenna positions.
We therefore replace the minimum with the smooth approximation
% log-sum-exp smooth minimum of x in R^{N_phi} (gamma > 0: smoothing parameter)
\begin{align}
    \operatorname{softmin}_\gamma(\vect{x})
    \triangleq
    -\frac{1}{\gamma}
    \ln\!\bigg(
    \sum_{i=1}^{\Phi}
    e^{-\gamma\,[\vect{x}]_i}
    \bigg),
    \label{eq:softmin}
\end{align}
where~$\gamma>0$ is a parameter that controls the accuracy of the approximation.
The resulting objective function is
\begin{align}
    J(\mat{P})
    \triangleq
    \operatorname{softmin}_\gamma\big(\vect{x}(\mat{P})\big),
    \label{eq:objective}
\end{align}
which we maximize with gradient ascent according to
% gradient ascent on the positions (eta > 0: step size, t: iteration index)
\begin{align}
    \mat{P}^{(t+1)}
    =
    \mat{P}^{(t)}
    +
    \eta\,\nabla_{\mat{P}}J\big(\mat{P}^{(t)}\big),
    \label{eq:gradient_ascent}
\end{align}
where $\eta>0$ is the step size and~$t$ is the iteration index.\footnote{The antennas remain in the $xy$-plane, because the derivative of~$J(\mat{P})$ with respect to the $z$-coordinates of the antennas is zero by symmetry.}
Gradient ascent is not guaranteed to find a global maximum of~$J(\mat{P})$, and, in general, the result depends on the initial positions~$\mat{P}^{(0)}$.
In our experiments, initially placing the antennas on a small ring led to good results.

%%%%%%%%%%%%%%%%%%%%%%%%%%%%%%%%%%%%%%%%%%%%%%%%%%%%%%%%%%%
%% Results
%%%%%%%%%%%%%%%%%%%%%%%%%%%%%%%%%%%%%%%%%%%%%%%%%%%%%%%%%%%

\section{Results}\label{sec:results}

We now demonstrate that the method proposed in~\fref{sec:arranging_minimum_scattering_antennas} can be used to optimize the arrangement of physically realizable antennas.\footnote{For physically realizable dipole and monopole antennas, for example, optimizing an arrangement based on the minimum-scattering approximation typically works well. For other antenna types, such as patch antennas, however, the effectiveness of our method remains an open question for future work.}
In particular, we optimize the positions of monopole antennas to achieve a high array gain~$\mathcal{A}(\varphi)$ in all directions~\mbox{$\varphi\in[0,2\pi)$} and evaluate the resulting arrangements using full-wave EM simulations and real-world measurements. 

\subsection{Antenna Setup}\label{sec:antenna_setup}

\begin{figure}[t]
    \centering
    \includegraphics{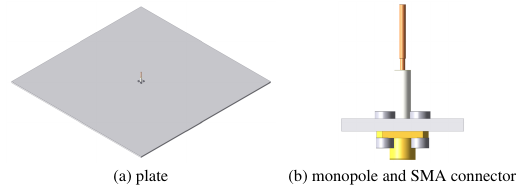}
\caption{Screenshots of the HFSS model of the monopole antenna in Fig.~\ref{fig:monopole}: (a) the whole ground plane, with the monopole antenna at its center, and (b) a close-up of the monopole antenna and the SMA connector.}

\label{fig:hfss_monopole}
\end{figure}

We consider quarter-wavelength monopole antennas designed for a frequency of~\SI{2.5}{\giga\hertz}.
Every monopole antenna is fed through an SMA connector~\cite{amphenol_rf_sma_panel_mount_jack_4_hole_flange_round_post} from below a square aluminum ground plane with a side length of~\SI{450}{\milli\meter}, as depicted in~\fref{fig:hfss_monopole}.
We approximate such monopole antennas as minimum-scattering antennas, which allows us to optimize the arrangement with the method from~\fref{sec:arranging_minimum_scattering_antennas}.

\subsection{Estimated Minimum-Scattering Approximation Parameters}\label{sec:estimated_antenna_parameters}

We now estimate the parameters required for the minimum-scattering approximation of the array gain introduced in~\fref{sec:arranging_minimum_scattering_antennas}: the electrical length~$\psi$, the coupling function~$c(\cdot)$, and the resistance ratio~$R_\up{d}/R_\up{r}$.
To this end, we follow the procedure described in~\fref{sec:parameter_estimation}. 

\subsubsection{Electrical Length $\psi$}

\begin{figure}[t]
    \centering
    \includegraphics{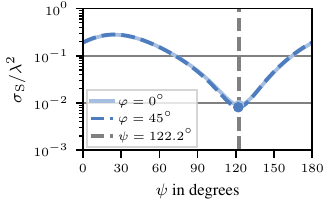}
\caption{Simulated normalized scattering cross section~$\sigma_\up{S}/\lambda^2$ of the monopole antenna as a function of the electrical length~$\psi$ of the open-circuited transmission line that we mathematically append to its port, for two incidence angles~$\varphi$ in the $xy$-plane ($\theta=\pi/2$). The dashed vertical line marks the mean of the two electrical lengths that minimize the scattering cross section for the respective incidence angle. For this electrical length, the monopole antenna closely approximates a canonical minimum-scattering antenna. }

\label{fig:minimum_scattering_reactance}
\end{figure}

\Fref{fig:minimum_scattering_reactance} shows the simulated scattering cross section of a single open-circuited monopole antenna as a function of the electrical length~$\psi$ for plane waves incident from two different directions. 
The minimizing electrical length depends only slightly on the direction of incidence. We therefore use the mean of the two minimizers, which is~$\psi=\SI{122.2}{\degree}$. 

\subsubsection{Coupling Function $c(\cdot)$}

Fitting~\fref{eq:coupling_function_general} to the samples of the coupling function obtained from full-wave EM simulations of two monopole antennas with different spacings shows that~\mbox{$Q=2$} already suffices for a close match and yields
\begin{align}
    c_\up{fit}(kd)
    =
    j_0(kd)-0.6082\,j_2(kd)+0.0811\,j_4(kd),
    \label{eq:coupling_function_fit}
\end{align}
which is shown in~\fref{fig:coupling_and_gain}(a).%

\subsubsection{Resistance Ratio $R_\up{d}/R_\up{r}$}

\begin{figure}[t]
    \centering
    \includegraphics{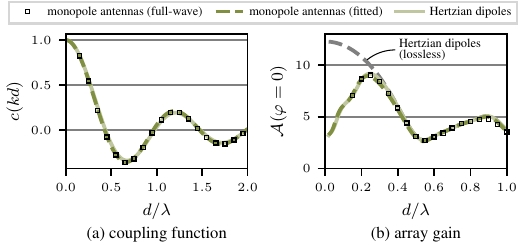}
\caption{(a)~Coupling function between two antennas as a function of the normalized spacing~$d/\lambda$. Shown are data points from full-wave EM simulations of two monopole antennas, the fitted coupling function~$c_\up{fit}$, and, for reference, the coupling function~$c_\up{Hertz}$ of Hertzian dipoles. (b)~Minimum-scattering approximation of the array gain~$\mathcal{A}(\varphi=0)$ of four antennas that are placed on the $x$-axis with uniform spacing~$d$, where~$\varphi=0$ is the direction in which the antennas are aligned. The fitted coupling function agrees well with the full-wave simulations in both panels and is close to that of Hertzian dipoles.
}
\label{fig:coupling_and_gain}
\end{figure}

To estimate~$R_\up{d}/R_\up{r}$, we simulate a uniform linear array of four monopole antennas for different spacings and select the ratio for which the array gain predicted with~$c_\up{fit}$ best matches the simulated array gain.
This yields~\mbox{$R_\up{d}/R_\up{r}=2.79\times10^{-3}$} (see~\fref{fig:coupling_and_gain}(b)).

\subsection{Optimized Arrangements}\label{sec:optimized_arrangements}
\begin{figure}[t]
    \centering
    \includegraphics{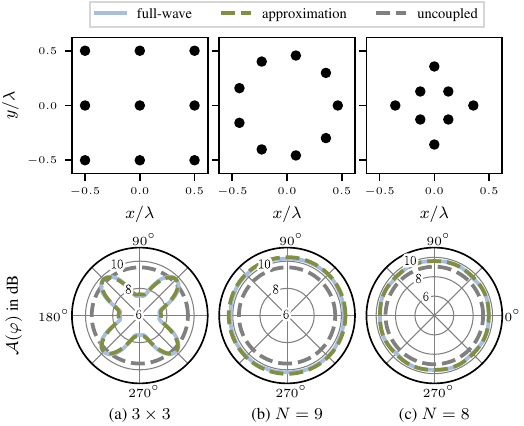}
\caption{Antenna arrangement (top row) and array gain~$\mathcal{A}(\varphi)$ (bottom row) assuming an ideal matching network for (a) a conventional $3\times3$ arrangement with $\lambda/2$ spacing, (b) an optimized arrangement of~$N=9$ antennas, and (c) an optimized arrangement of~$N=8$ antennas. We show the array gain extracted directly from a full-wave EM simulation of the respective arrangement and the array gain predicted by the minimum-scattering approximation, together with the theoretical array gain~$\mathcal{A}(\varphi)=N$ of ideal uncoupled antennas. The minimum-scattering approximation agrees well with the full-wave EM simulation for all three arrangements, and both optimized arrangements achieve a higher array gain than ideal uncoupled antennas in all directions in the $xy$-plane.}

\label{fig:array_layouts}
\end{figure}
We now use the minimum-scattering approximation to find arrangements with a high array gain in all directions in the $xy$-plane. 
Specifically, we optimize the arrangements of~$N=9$ and of~$N=8$ antennas, which results in the antenna positions shown in~\fref{fig:array_layouts}(b) and~\fref{fig:array_layouts}(c), respectively.
For comparison, we also consider a conventional~$3\times3$ arrangement with $\lambda/2$ spacing, which is shown in~\fref{fig:array_layouts}(a).

To assess the accuracy of the minimum-scattering approximation, we compare it with full-wave EM simulations.
To this end, for each arrangement, we extract~$\oper{S}_{\up{R}_\up{RR}}$ and~$\oper{S}_{\up{R}_\up{FR}}$ from a full-wave EM simulation. 
From these two operators, we compute the array gain~$\mathcal{A}(\varphi)$, assuming an ideal matching network as described in~\fref{sec:gain_metrics}.
The bottom row of~\fref{fig:array_layouts} compares the array gain obtained from a full-wave EM simulation with the minimum-scattering approximation for the three arrangements.
The two methods of calculating the array gain agree well for all three arrangements. 
Next, we compare the array gain of the arrangements found by our method with the array gain of the conventional~$3\times3$ arrangement.
The array gain of the conventional~$3\times3$ arrangement varies strongly over the directions in the $xy$-plane and is below the theoretical array gain of nine ideal uncoupled antennas in most of these directions.
In contrast, the array gain of both optimized arrangements is nearly constant over the directions in the $xy$-plane and exceeds the array gain of the same number of ideal uncoupled antennas in all of these directions.
We conclude that mutual coupling can be advantageous in the sense that it can increase the array gain beyond that of ideal uncoupled antennas over a wide range of directions.
In addition, we note that both optimized arrangements have a smaller footprint than the conventional~$3\times3$ arrangement.

\subsection{Real-World Measurements}\label{sec:measurements}
\begin{figure}[t]
    \centering
    \includegraphics{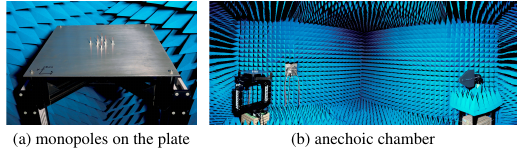}
\caption{Measurement setup at ETH Zurich: (a) monopole antennas on the ground plane, which is mounted on a positioner, and (b) the anechoic chamber with the positioner (left) and the measurement antenna (right).}

\label{fig:chamber_photos}
\end{figure}

\begin{figure}[t]
    \centering
    \includegraphics{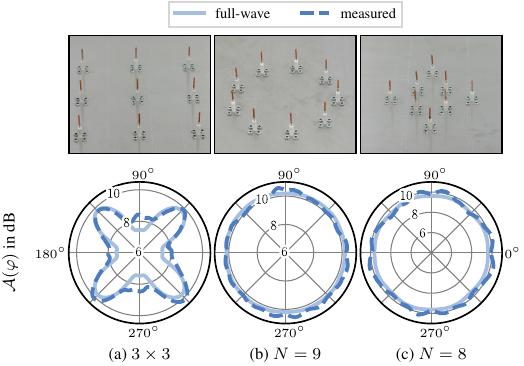}
\caption{Photos of the measured antennas (top row) and array gain~$\mathcal{A}(\varphi)$ with an ideal matching network (bottom row) for (a) a conventional $3\times3$ arrangement with $\lambda/2$ spacing, (b) an optimized arrangement of~$N=9$ antennas, and (c) an optimized arrangement of~$N=8$ antennas. The array gain is shown for the full-wave EM simulation and for the measurement. The measurement agrees well with the full-wave EM simulation.}

\label{fig:array_measured}
\end{figure}

\begin{figure}[t]
    \centering
    \includegraphics{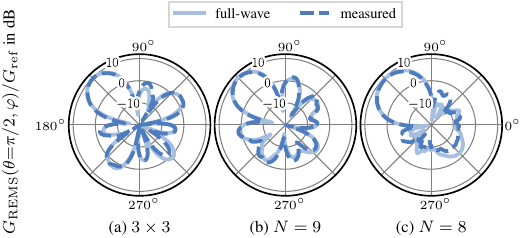}
\caption{Gain~$G_\up{REMS}$ normalized by the reference gain~$G_\up{ref}$ in the $xy$-plane for a beam steered towards~$\varphi=\SI{135}{\degree}$ with an ideal matching network, simulated and measured, for the arrangements in Fig.~\ref{fig:array_layouts}. The measurement agrees well with the full-wave EM simulation.}

\label{fig:array_beams}
\end{figure}

To assess whether the results of the full-wave EM simulations hold up when the arrangements are actually built, we next compare them with real-world measurements.
We measured every arrangement in the anechoic chamber shown in~\fref{fig:chamber_photos}.
Specifically, we measured the scattering parameters between the antenna ports, which correspond to~$\oper{S}_{\up{R}_\up{RR}}$, and we measured the far field in the $xy$-plane with the measurement antenna~\cite{rohde_schwarz_he400bc}, which yields~$\oper{S}_{\up{R}_\up{FR}}$.
We conducted all measurements using a vector network analyzer (VNA)~\cite{rohde_schwarz_znbt}.
From the measured operators, we compute the array gain, assuming an ideal matching network, in the same way as from the simulated operators.
For the normalization in~\fref{eq:array_gain}, we use the simulated reference gain~$G_\up{ref}$ for the simulated array gain and the measured reference gain for the measured array gain.
We obtained the measured reference gain from a single monopole antenna at the center of the ground plane.
\Fref{fig:array_measured} shows the simulated and measured array gains that the three arrangements would achieve with an ideal matching network.
For all three arrangements, the measurements agree well with the full-wave EM simulations, which validates the simulation approach used in this paper.
The array gain captures only the peak of a beam and provides no information about the shape of the beam, e.g., its beamwidth or its sidelobes.
To give an impression of the shape of the beams, we show an example in~\fref{fig:array_beams}, in which a beam is steered towards~$\varphi=\SI{135}{\degree}$. 
Here too, the measured beams agree well with the simulated beams.\footnote{One could also optimize the antenna positions with respect to criteria other than the array gain, e.g., the sidelobe level.}

\subsection{Effect of Non-Ideal Matching and Frequency Dependence}\label{sec:frequency_dependence_and_matching_network}
\begin{figure}[t]
    \centering
    \includegraphics{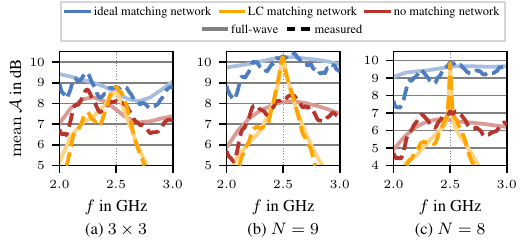}
\caption{Mean of the array gain~$\mathcal{A}$ over all directions in the $xy$-plane as a function of the frequency~$f$ for the arrangements in Fig.~\ref{fig:array_layouts}. The mean array gain is shown for the full-wave EM simulation and for the measurement, each with an ideal matching network, with an LC matching network designed for \SI{2.5}{\giga\hertz}, and without a matching network. The LC matching network achieves the array gain of the ideal matching network only in a narrow band around \SI{2.5}{\giga\hertz}. Without a matching network, the array gain of the optimized arrangements is much lower than with an ideal matching network.}

\label{fig:frequency_dependence}
\end{figure}

All simulation and measurement results shown so far assume an ideal matching network.
Moreover, they only consider the array gain at the design frequency of~\SI{2.5}{\giga\hertz}.
We therefore now analyze how the array gain of the three arrangements depends on the matching network and on the frequency. 
\Fref{fig:frequency_dependence} shows the array gain averaged over all directions in the $xy$-plane for frequencies from~\SI{2}{\giga\hertz} to~\SI{3}{\giga\hertz}.
For all frequencies, we use the reference gain~$G_\up{ref}$ at~\SI{2.5}{\giga\hertz}.
We compare three cases: (i)~an ideal matching network, i.e., a network that satisfies the lossless and power-matched conditions in~\fref{eq:ideal_matching_network_lossless} and~\fref{eq:ideal_matching_network} at every frequency; (ii)~an LC matching network, which consists of ideal capacitors and inductors and is designed to be ideal at~\SI{2.5}{\giga\hertz}; and (iii)~no matching network, i.e., the PAs, which have an output impedance of~\SI{50}{\ohm}, are connected directly to the antenna ports.
Specifically, we design the LC matching network based on the full-wave EM simulation of the respective arrangement at~\SI{2.5}{\giga\hertz} following~\cite{nie_hochwald_stauffer_systematic_design_of_large_scale_multiport_decoupling_networks}, and we assume the same matching network when computing the array gain from the measurements. 
With an ideal matching network, the array gain of both optimized arrangements varies only slightly over frequency.
With the LC matching network, the array gain reaches that of the ideal matching network only at~\SI{2.5}{\giga\hertz} and drops quickly away from this frequency.
Without a matching network, the array gain of both optimized arrangements is well below that with an ideal matching network.
We conclude that maintaining the array gain over a wider frequency range requires a sufficiently broadband matching network. 

%%%%%%%%%%%%%%%%%%%%%%%%%%%%%%%%%%%%%%%%%%%%%%%%%%%%%%%%%%%
%% Conclusions
%%%%%%%%%%%%%%%%%%%%%%%%%%%%%%%%%%%%%%%%%%%%%%%%%%%%%%%%%%%
\section{Conclusions}\label{sec:conclusions}
We have proposed a method for arranging physically realizable antennas such that their array gain is optimized in all directions in the $xy$-plane.
The method applies to all antennas that can be approximated as minimum-scattering antennas.
Using this method, we have designed and fabricated optimized arrangements of eight and nine monopole antennas.
Both optimized arrangements achieve an array gain that exceeds that of the same number of ideal uncoupled antennas in every direction in the $xy$-plane, while occupying a smaller footprint than a conventional $3\times3$ arrangement with $\lambda/2$ spacing.
Furthermore, we have shown that achieving this array gain requires a matching network, whose frequency dependence must be taken into account.
Our results show that mutual coupling is not necessarily detrimental and can be exploited to increase the array gain.

%%%%%%%%%%%%%%%%%%%%%%%%%%%%%%%%%%%%%%%%%%%%%%%%%%%%%%%%%%%
%% Appendix
%%%%%%%%%%%%%%%%%%%%%%%%%%%%%%%%%%%%%%%%%%%%%%%%%%%%%%%%%%%
\balance
%%%%%%%%%%%%%%%%%%%%%%%%%%%%%%%%%%%%%%%%%%%%%%%%%%%%%%%%%%%
%% A Proofs
%%%%%%%%%%%%%%%%%%%%%%%%%%%%%%%%%%%%%%%%%%%%%%%%%%%%%%%%%%%
\appendix[Derivation of the Radiating Gain in~\eqref{eq:defi_G_R_ideal}]\label{app:proofs}
We now show that, using an ideal matching network, the power~$P_\up{R}$ that the radiating structure accepts equals the PA available power~$P_\up{A}$. Concretely,
\begin{align}
    P_\up{R}
    &\overset{\textnormal{(a)}}{=}
    \|\phv{a}_\up{R}\|_2^2-\|\phv{b}_\up{R}\|_2^2
    \overset{\textnormal{(b)}}{=}
    \|\phv{a}_\up{M}\|_2^2-\|\phv{b}_\up{M}\|_2^2
    \\
    &\overset{\textnormal{(c)}}{=}
    \phv{a}_\up{M}^\He
    (\mat{I}_N-\mat{S}_\up{in}^\He\mat{S}_\up{in})
    \phv{a}_\up{M}
    \overset{\textnormal{(d)}}{=}
    \phv{a}_\up{M}^\He
    (\mat{I}_N-\mat{S}_\up{RF}\mat{S}_\up{RF}^\He)
    \phv{a}_\up{M}
    \\
    &\overset{\textnormal{(e)}}{=}
    \phv{v}_\up{Tx}^\He
    \mat{K}_{\phv{v}_\up{Tx}}^\He
    (\mat{I}_N-\mat{S}_\up{RF}\mat{S}_\up{RF}^\He)^{-1}
    \mat{K}_{\phv{v}_\up{Tx}}
    \phv{v}_\up{Tx}
    \\
    &\overset{\textnormal{(f)}}{=}
    \frac{1}{4}\phv{v}_\up{Tx}^\He
    \Re\{\mat{Z}_\up{Tx}\}^{-1}
    \phv{v}_\up{Tx}
    \overset{\textnormal{(g)}}{=}
    P_\up{A}.
    \label{eq:proof_power}
\end{align}
Here,~(a) follows from the definition of~$P_\up{R}$ and (b)~follows from~$\mat{S}_\up{M}^\He\mat{S}_\up{M}=\mat{I}_{2N}$ and the input-output relation of the matching network in~\fref{eq:matrix_SM}.
Furthermore, (c)~follows from~$\phv{b}_\up{M}=\mat{S}_\up{in}\phv{a}_\up{M}$, which holds because~$\mat{S}_\up{in}$ describes the scattering parameters seen by the PAs; (d)~follows from the power-matched condition~$\mat{S}_\up{in}=\mat{S}_\up{RF}^\He$ in~\fref{eq:ideal_matching_network}; and (e)~follows from the structure of the Th\'evenin-equivalent circuits of the PAs, which implies~$\phv{a}_\up{M}=\mat{K}_{\phv{v}_\up{Tx}}\phv{v}_\up{Tx}+\mat{S}_\up{RF}\phv{b}_\up{M}$, so that inserting~$\phv{b}_\up{M}=\mat{S}_\up{RF}^\He\phv{a}_\up{M}$ and solving for~$\phv{a}_\up{M}$ yields~$\phv{a}_\up{M}=(\mat{I}_N-\mat{S}_\up{RF}\mat{S}_\up{RF}^\He)^{-1}\mat{K}_{\phv{v}_\up{Tx}}\phv{v}_\up{Tx}$.
Moreover, (f)~follows from inserting the definitions of~$\mat{K}_{\phv{v}_\up{Tx}}$ in~\fref{eq:defi_K} and~$\mat{S}_\up{RF}$ in~\fref{eq:defi_S_RF} into the previous expression, and (g)~follows from the definition of~$P_\up{A}$ in~\fref{eq:defi_PA}.
Finally, it follows from~$P_\up{R}=P_\up{A}$ that~$G_\up{REMS}(\phv{v}_\up{Tx};\theta,\varphi)=G_\up{R}(\phv{a}_\up{R};\theta,\varphi)$.
%

%%%%%%%%%%%%%%%%%%%%%%%%%%%%%%%%%%%%%%%%%%%%%%%%%%%%%%%%%%%
%% Bibliography
%%%%%%%%%%%%%%%%%%%%%%%%%%%%%%%%%%%%%%%%%%%%%%%%%%%%%%%%%%%
\bstctlcite{IEEEexample:BSTcontrol}
\bibliographystyle{IEEEtran}
\bibliography{bib/publishers,bib/journals_proceedings_ect,bib/library}

\end{document}